\documentclass[aps,prl,reprint,twocolumn,amsmath,amssymb,superscriptaddress,floatfix]{revtex4-2}
\usepackage{xcolor,booktabs,graphicx}%
\usepackage[colorlinks,allcolors=blue!50!black]{hyperref}
\newcommand{\NumPruneTheta}{12}
\newcommand{\NumRatioCCSDTICthreeGtwentyfiveUthreeNseven}{82}

\begin{document}

\title{Interaction-complete hierarchies of equations of motion for strongly correlated dissipative quantum impurities}

\author{Thomas Blommel}
\affiliation{Department of Chemistry, University of California, Santa Barbara, California, USA}
\affiliation{Materials Department, University of California, Santa Barbara, California, USA}

\author{Vojtech Vlcek}
\affiliation{Department of Chemistry, University of California, Santa Barbara, California, USA}
\affiliation{Materials Department, University of California, Santa Barbara, California, USA}

\date{\today}

\begin{abstract}
Simulating open quantum impurities with strong local interactions and dissipation remains challenging when non-Markovian baths require accurate continuum representations. We introduce closures of the cumulant equation-of-motion hierarchy, which we call the interaction-complete (IC) levels, that keep every on-site two-body term and discard only impurity-bath hopping terms, unlike density-matrix coupled cluster, which breaks down in such baths. Every IC level finds a physical, stable stationary state from weak to very strong interaction, with and without loss, and converges systematically to exact and tensor-network benchmarks with an intrinsic error estimate. Orbital-basis pruning retains less than one percent of the unknowns while preserving interaction completeness. Applied to a Hubbard impurity with pair loss, the IC levels resolve the resonance at the chemical potential across the loss-driven crossover and its time-resolved spectra after sudden loss quenches.
\end{abstract}

\maketitle

\begin{figure}[t]
\includegraphics[width=\columnwidth]{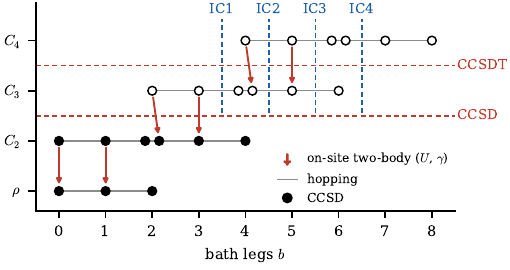}
\caption{Classes of cumulant elements (circles) by order and by number of bath legs $b$. Gray lines are hopping terms. Red arrows are on-site two-body terms and point into the class whose equation contains them. Filled circles are the classes of CCSD. Dashed lines are cuts, which separate kept classes from classes set to zero: red horizontal cuts are rank truncations, which keep the classes below, and blue vertical cuts are IC$n$, which keeps $\rho$, $C_2$ and the classes to the left.\label{fig:class}}
\end{figure}

\textit{Introduction.}---In open quantum systems, strong local interactions and engineered dissipation generate related emergent many-body phenomena, including narrow resonances shaped by non-Markovian reservoirs~\cite{Stefanini2025,Qu2025,sonner_semigroup_2025,Vanhoecke2026}. Describing such dynamics systematically remains a central challenge as experiments gain control over structured environments and local loss~\cite{Sponselee2018,Honda2023,Corman2019}. A prototypical example is an open quantum impurity, a few strongly interacting orbitals that exchange particles with a bath.

Representing a continuous bath by auxiliary damped orbitals, or pseudomodes, maps the impurity and bath onto a single Lindblad equation~\cite{Garraway1997,tamascelli_nonperturbative_2018,Park2024,huang_coupled_2026,Thoenniss2025}, yet baths accurate enough to capture narrow resonances exceed numerically exact Lindblad solvers~\cite{Arrigoni2013,Dorda2014,Dorda2015}. Equation-of-motion methods instead truncate an infinite hierarchy in which each correlation function couples to higher-order ones~\cite{MartinSchwinger1959,Bonitz2016}. Among them, density-matrix coupled cluster, a superoperator generalization of the quantum-chemistry ansatz~\cite{DzhioevKosov2015,ShushkovMiller2019,C3L}, truncates this hierarchy at fixed cumulant order and succeeds at weak to intermediate correlation~\cite{C3L}. Other truncations exist but lack a clear criterion for which correlations to neglect~\cite{Plankensteiner2022,Kerber2025} or turn unstable at strong interaction~\cite{Joost2022DSL,Akbari2012}. Because on-site two-body interactions and dissipation couple each cumulant order to the next, fixed-order truncation discards part of those local terms. Hence there is a need for a systematic closure reliable for baths that accurately describe the continuum at strong interaction and loss.

In this Letter we introduce a closure rule for the cumulant equation-of-motion hierarchy that stays accurate and stable where rank-truncated coupled cluster breaks down. Rather than cutting by cumulant order, our rule keeps every on-site two-body term, Hamiltonian or dissipative, and truncates the hierarchy only by discarding impurity-bath hopping terms. It yields a systematic sequence of closures, which we call the interaction-complete (IC) levels, each forming a selected-amplitude coupled-cluster method~\cite{Piecuch2010,ShenPiecuch2012,GururanganPiecuch2023}. Closed-bath methods such as the noncrossing approximation~\cite{EcksteinWerner2010}, equation-of-motion decoupling~\cite{Lacroix1981,Kashcheyevs2006} and the second-order von Neumann approach~\cite{PedersenWacker2005} likewise treat the on-site interaction exactly, while hierarchical equations of motion~\cite{Jin2008,LiHEOM2012,Dan2023,Xu2026} preserve the local Liouvillian in a linear bath-excitation hierarchy. The IC levels share only this principle with them, closing the nonlinear cumulant equations of motion for pseudomode baths while remaining exact for a noninteracting impurity at every level~\cite{companion}.

Benchmarked against exact diagonalization and tensor-network calculations, the IC levels converge systematically and successive levels provide an intrinsic error estimate. From weak to very strong interaction, with and without loss, every IC level finds a physical, stable stationary state, whereas rank-truncated coupled cluster breaks down in baths that accurately describe the continuum, with loss or beyond weak interaction. Further, because correlations concentrate in a few dominant bath modes, as in impurity ground states~\cite{Debertolis2021}, orbital-basis pruning preserves interaction completeness while retaining less than one percent of the unknowns~\cite{companion}.

We demonstrate the method on an Anderson impurity with a Hubbard interaction and two-body pair loss coupled to a non-Markovian bath, a setting accessible with ultracold atoms~\cite{Riegger2018} and proposed for a dissipative Kondo effect~\cite{Stefanini2025}. With pruning we follow the evolution of the resonance at the chemical potential across the pair-loss crossover, as its origin changes from the Hubbard interaction to the loss~\cite{Stefanini2025,Qu2025,sonner_semigroup_2025,Vanhoecke2026}. We also obtain time-resolved spectra of this resonance following sudden quenches of the loss rate.

\begin{figure*}[t]
\includegraphics[width=\textwidth]{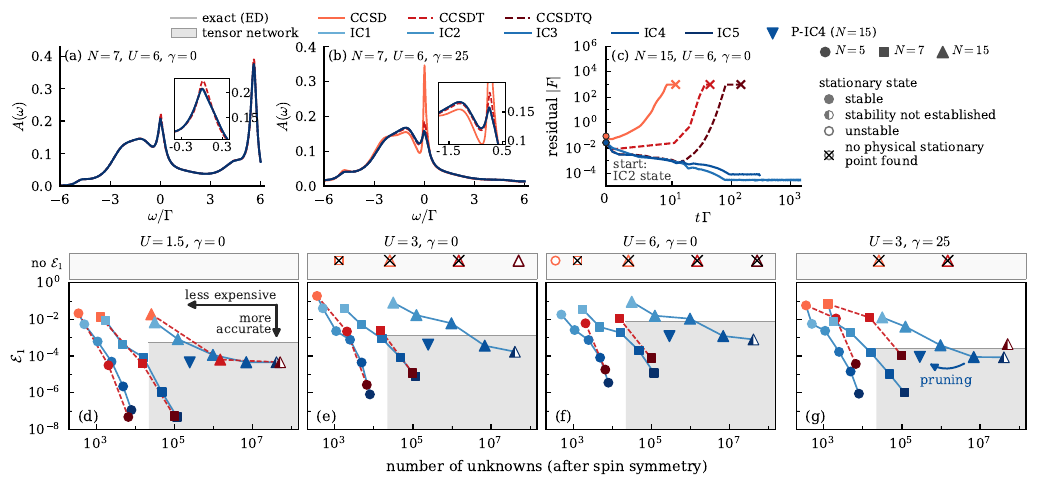}%
\caption{(a), (b) Spectral function at $N=7$ and $U=6$ against exact diagonalization (ED), CCSD in (b) only; insets, the
region around $\omega=0$. (c) Residual $|F|$~\cite{companion}, the largest time derivative among the unknowns, during propagation
from the IC2 stationary state; crosses, divergence. (d)--(g) $\mathcal E_1$ against the
number of unknowns; with loss, $U=1.5$ and $U=6$
give the same stationary-state outcomes and nearly the same errors. Circles $N=5$ and squares $N=7$ against ED; triangles
$N=15$ (downward: P-IC4, Fig.~\ref{fig:pruning}) against the tensor network. Gray band, numerical uncertainty of the tensor-network reference. Filled
markers, stable; half-filled, stability not established; open, unstable; crossed, no physical stationary point found; markers
in the strip have no $\mathcal E_1$.\label{fig:main}}
\end{figure*}

\textit{Cumulant hierarchy and closures.}---We consider a finite correlated region coupled by single-particle hopping to one or more noninteracting reservoirs represented by damped pseudomodes~\cite{companion}. The correlated region comprises one or more impurity orbitals subject to general local two-body Hamiltonian interactions, such as Hubbard or Kanamori couplings, and local two-body Lindblad dissipation. The total density matrix $\hat\rho$ obeys
\begin{equation}
\frac{d\hat\rho}{dt}=-i[\hat H,\hat\rho]+\sum_{\lambda}\big(2\hat L_\lambda\hat\rho\hat L_\lambda^\dagger-\{\hat L_\lambda^\dagger\hat L_\lambda,\hat\rho\}\big),
\label{eq:lindblad}
\end{equation}
where $\hat H$ is the Hamiltonian, $\{\cdot,\cdot\}$ is the anticommutator and $\lambda$ runs over the bath pseudomode damping and the local dissipative processes. The equations of motion couple the one-body density matrix $\rho$ and the cumulants $C_k$ of order $k\ge2$, whose elements carry $k$ annihilator and $k$ creator indices (legs) on impurity or bath orbitals. Any on-site two-body term couples elements of order $k$ to elements of order $k+1$ while leaving the number of bath legs $b$ unchanged, whereas hopping terms couple elements of equal order whose $b$ differs by one~\cite{companion}. Writing $C_k^{(b)}$ for the elements of $C_k$ with $b$ bath legs, the equations of motion have the structure
\begin{equation}
\frac{d}{dt}C_k^{(b)}=\mathcal L_{\rm int}\,C_{k+1}^{(b)}+\mathcal L_{\rm hop}\,C_k^{(b\pm1)}+\dots,
\label{eq:structure}
\end{equation}
where the linear maps $\mathcal L_{\rm int}$ and $\mathcal L_{\rm hop}$ collect the on-site two-body terms and the hopping terms of Eq.~\eqref{eq:lindblad}, and the dots stand for one-body terms, which change neither $k$ nor $b$, and products of lower-order cumulants from the on-site two-body terms. Each cumulant element is characterized by its order $k$ and its numbers of impurity and bath legs. Collecting elements with the same order and leg counts into classes produces the coupling graph of Fig.~\ref{fig:class}, shown for a single spinful impurity orbital.

Density-matrix coupled cluster generalizes the quantum-chemistry ansatz to Liouville space as $|\hat\rho\rangle\!\rangle=e^{\mathcal T}|\hat\rho_{\rm ref}\rangle\!\rangle$, where $\hat\rho_{\rm ref}$ is a Gaussian reference state with one-body density matrix $\rho_{\rm ref}$ and $\mathcal T=\sum_k\mathcal T_k$ is a sum of $k$-fold excitation superoperators~\cite{DzhioevKosov2015,C3L}. Truncating $\mathcal T$ at rank $K$ yields superoperator CCSD, CCSDT and CCSDTQ for $K$ equal to two, three and four. In the orbital basis of superoperators annihilated by the trace, the amplitudes $t^{(k)}$ of $\mathcal T_k$ are the order-$k$ cumulants~\cite{C3L,companion},
\begin{equation}
t^{(1)}=\rho-\rho_{\rm ref},\qquad t^{(k)}=C_k\quad(k\ge2).
\label{eq:identity}
\end{equation}
Truncation at rank $K$ therefore sets every cumulant above order $K$ to zero, a horizontal cut in Fig.~\ref{fig:class} that crosses only arrows of on-site two-body terms. Superoperator CCSD ($C_3=0$) coincides with the dynamically screened ladder approximation~\cite{Joost2022DSL} extended to two-body loss~\cite{DSL}.

The IC levels cut Fig.~\ref{fig:class} vertically instead, so they keep every on-site two-body term and cut only hopping terms. In the notation of Eq.~\eqref{eq:structure}, the two closure families are~\cite{companion}
\begin{equation}
\begin{aligned}
\mathrm{rank}\ K:&\quad C_k=0 &&(k>K),\\
\mbox{IC$n$}:&\quad C_k^{(b)}=0 &&(k\ge3,\ b>n+2;\ n\ge1).
\end{aligned}
\label{eq:cuts}
\end{equation}
Because every on-site two-body term preserves $b$, as the first term of Eq.~\eqref{eq:structure} shows, every term that an IC level omits is linear in the hopping regardless of the number of impurity orbitals, baths or local two-body couplings. Unlike a rank truncation, an IC level therefore omits no term proportional to the interaction or the loss strength. For a single spinful orbital, IC1 augments CCSD with the two classes of $C_3$ brought into the $C_2$ equations by the on-site two-body terms. Applying either closure to the two-time equations given by the quantum regression theorem~\cite{Lax1963} yields the retarded Green's function $G^R$~\cite{DSL,companion}.

\textit{Model.}---To benchmark the IC levels and study dissipative many-body dynamics, we consider a single-orbital Anderson impurity with level $\varepsilon_d$, Hubbard interaction $U$ and pair-loss jump operator $\hat L_{\rm loss}=\sqrt{\gamma}\,\hat d_\downarrow\hat d_\uparrow$, where $\hat d_\sigma$ annihilates an impurity fermion of spin $\sigma$, so a doubly occupied impurity loses its pair at a rate of twice $\gamma$. The impurity hops to a noninteracting bath of finite bandwidth at inverse temperature $\beta$ and zero chemical potential, with spectral density $2\pi J(\omega)=\Gamma$ inside the band $|\omega|\le\omega_c$, falling smoothly to zero at the band edges~\cite{companion}. Each spin has $N$ orbitals, the impurity and $N-1$ pseudomodes. In units of $\Gamma$ we set $\omega_c=5$, $\varepsilon_d=-1.5$ and $\beta=200$.

\textit{Accuracy and stability.}---The error of a stationary spectral function, $A(\omega)=-\mathrm{Im}\,G^R(\omega)/\pi$,
is its distance $\mathcal E_1=\int_{|\omega|\le6}d\omega\,|A(\omega)-A_{\rm ref}(\omega)|$ from a reference
(Fig.~\ref{fig:main}). Baths with $N=5$ and $N=7$ allow exact diagonalization (ED) but do not describe the
continuum accurately, whereas $N=15$, the triangles in Fig.~\ref{fig:main}(d)--(g), and $N=25$ accurately describe the continuum. For $N=15$ we compare against a tensor-network
reference~\cite{sonner_semigroup_2025}.

Figure~\ref{fig:main}(a) and (b) compare, at $U=6$ without and with loss, the rank truncations with IC levels of similar cost, where IC3
has nearly as many unknowns as CCSDT, and IC5 as CCSDTQ. CCSD and CCSDT overestimate the height of the resonance at the chemical potential
(insets), on which the physics of this Letter rests. CCSD does so more strongly in Fig.~\ref{fig:main}(b) and has no physical
stationary state without loss. CCSDTQ, IC3 and IC5 lie on ED, so in this small bath the highest rank truncation is
still accurate.

In Fig.~\ref{fig:main}(d), at $U=1.5$ without loss, the IC levels are as accurate as the rank truncations. The IC levels gain the advantage at larger $U$
in Fig.~\ref{fig:main}(e) and (f) and with loss in Fig.~\ref{fig:main}(g), because only the rank truncations omit terms
proportional to $U$ and $\gamma$. With loss at $N=7$, the squares in Fig.~\ref{fig:main}(g), the error of CCSDT is
\NumRatioCCSDTICthreeGtwentyfiveUthreeNseven times that of IC3. The IC levels
converge systematically. Against ED every level lowers the error, and every IC level has a physical, stable stationary state there, whereas CCSD has none at $N=7$ for $U\ge3$ without loss. Because the error falls monotonically and uniformly from level to level, the distance between successive levels tracks the error of the lower one, a robust error estimate where no reference solution is available.

\begin{figure}[t]
\includegraphics[width=\columnwidth]{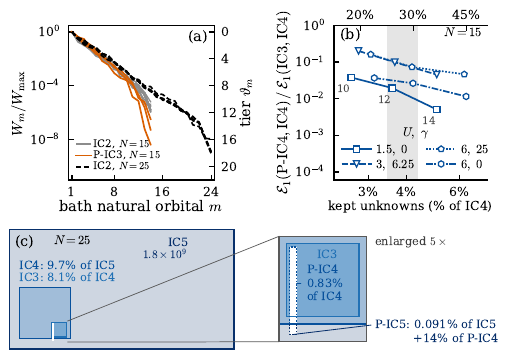}
\caption{(a) Weights $W_m/W_{\max}$ of the bath natural orbitals $m$ (right axis, tier $\vartheta_m$) from IC2 and from P-IC3, for $0\le U\le6$, $0\le\gamma\le25$. (b) $\mathcal E_1$ between P-IC4 and IC4, relative to that between IC3 and IC4, against the kept unknowns (top axis, percent of IC3). Each curve is one parameter set, with $\Theta$ of ten, twelve and fourteen; shaded, $\Theta=\NumPruneTheta$ as in Fig.~\ref{fig:physics}. (c) Sets of kept unknowns at $N=25$, areas proportional to sizes: IC3 inside IC4 inside IC5 (filled); P-IC4, mostly inside IC3, and P-IC5 (white, dotted).\label{fig:pruning}}
\end{figure}

\begin{figure*}[t]
\includegraphics[width=\textwidth]{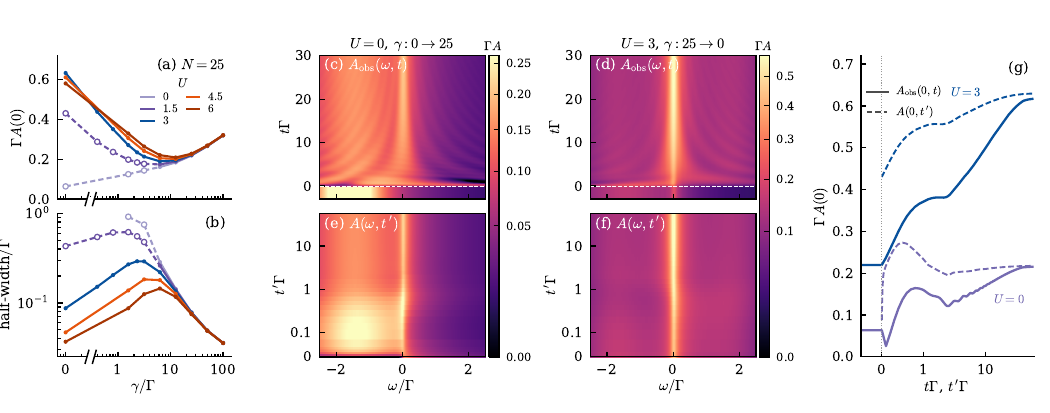}%
\caption{(a) Height $A(0)$ and (b) half-width of the resonance at the chemical potential against $\gamma$ for $0\le U\le6$ (P-IC4 at $N=25$ in all panels); $\gamma=0$ lies beyond the axis break. Filled markers and solid lines mark a separate maximum near $\omega=0$; open markers and dashed lines mark none. (c), (d) $A_{\rm obs}(\omega,t)$ for the loss switched on at $U=0$ and off at $U=3$, with the stationary spectrum before the switch at negative times. (e), (f) $A(\omega,t')$ for the same switches. Color: square root of $A$, per column; negative values shown as zero. (g) Height against $t$ (solid) and $t'$ (dashed). The dotted line in (g) and the dashed lines in (c), (d) mark the time of the switch.\label{fig:physics}}%
\end{figure*}

The key result concerns the near-continuum bath, $N=15$.
From $U=3$ without loss every coupled-cluster rank truncation has either no physical stationary state or an unstable one,
and with loss CCSD and CCSDT have no physical stationary state at any $U$ (strips of Fig.~\ref{fig:main}(e)--(g)). In contrast, every IC level finds a
physical, stable stationary state throughout. Rank-truncated coupled cluster therefore cannot treat near-continuum baths with loss or beyond weak interaction. IC4 and
IC5 agree with the tensor network within its uncertainty (gray band). In Fig.~\ref{fig:main}(c), at $U=6$ and from the IC2 stationary state, the rank truncations diverge while IC3 and IC4 relax.

\textit{Pruning.}---In practice IC4 is accurate but costly, because a class with $b$ bath legs has of the order of $N^b$ elements. Pruning removes most of these elements, chosen from a lower-level calculation~\cite{companion}. It works in the bath natural orbitals of Fig.~\ref{fig:pruning}(a), whose weights fall by an order of magnitude every two to three orbitals. Pruned IC$n$ (P-IC$n$) ranks these orbitals in tiers by weight and drops an element with five or more bath legs when the tiers of its bath legs sum to more than a threshold $\Theta$~\cite{companion}. A larger $\Theta$ keeps more elements and brings P-IC$n$ closer to IC$n$. The pruning rule depends only on bath legs, which the on-site two-body terms leave unchanged, so P-IC$n$ discards no on-site two-body term~\cite{companion}.

Pruning buys the accuracy of IC4 for less than the cost of IC3. For $N=15$, P-IC4 at $\Theta=\NumPruneTheta$ is ten to fifty
times closer to IC4 than IC3 is, with less than a third of the unknowns of IC3 (Fig.~\ref{fig:pruning}(b)), and it is as accurate
as IC4 against the tensor network (downward triangles in Fig.~\ref{fig:main}). For $N=25$, P-IC4 keeps less than one percent of
the unknowns of IC4 and P-IC5 has only fourteen percent more than P-IC4, so this bath and the convergence check of the IC levels are both
within reach (Fig.~\ref{fig:pruning}(c)).

\textit{Resonance across the pair-loss crossover.}---With the accuracy of P-IC4 established, we turn to the impurity with interaction $U$ and pair loss $\gamma$, whose resonance at the chemical potential has two origins. Without loss the interaction produces the resonance of the interacting impurity~\cite{Hewson1993}, and without interaction strong loss produces the loss-induced resonance~\cite{Stefanini2025,Qu2025,sonner_semigroup_2025}. With both, the resonance first fades and then re-emerges as the loss grows~\cite{Vanhoecke2026}. We determine how the loss and the interaction each act on the resonance produced by the other, using its height $A(0)$ and its half-width (Fig.~\ref{fig:physics}(a) and (b)).

For every $U>0$ the height in Fig.~\ref{fig:physics}(a) first falls as the loss grows, to a minimum roughly three times below its value without loss, and then rises again. The loss thus first suppresses the resonance of the interacting impurity, without ever removing it, and then builds the loss-induced resonance in its place. At strong loss the curves for all $U$ merge, in the height and in the half-width of Fig.~\ref{fig:physics}(b). The curves at fixed $\gamma$ show that the interaction acts differently. From the smallest nonzero $\gamma$ on, the height increases with $U$ and the half-width decreases, so the interaction only enhances the loss-induced resonance.

\textit{Formation of the resonance after the loss is switched on or off.}---We now turn to the dynamics of the resonance at the chemical potential. Transients of the magnetization, spin correlations and the conductance have been computed for impurities with pair loss~\cite{Qu2025,Vanhoecke2026}, and in closed impurities the Kondo resonance forms after a quench~\cite{CohenGullReichmanMillis2014,Antipov2017,Krivenko2019,NghiemCosti2017} over a time of the order of its inverse width~\cite{Nordlander1999}. We study two cases, the formation of the loss-induced resonance after the loss is switched on (at $U=0$, from $\gamma=0$ to $\gamma=25$) and the recovery of the resonance of the interacting impurity, which the loss had suppressed, after the loss is switched off (at $U=3$, from $\gamma=25$ to $\gamma=0$). We resolve both in frequency with two time-dependent spectra~\cite{companion}, defined from the retarded Green's function $G^R(t,t')$ of the impurity,
\begin{equation}
\begin{aligned}
A(\omega,t')&=-\frac{1}{\pi}\,\mathrm{Im}\int_0^\infty d\tau\,e^{i\omega\tau}\,G^R(t'+\tau,t'),\\
A_{\rm obs}(\omega,t)&=-\frac{1}{\pi}\,\mathrm{Im}\int_0^\infty d\tau\,e^{i\omega\tau}\,G^R(t,t-\tau).
\end{aligned}
\label{eq:twospectra}
\end{equation}
The first is the spectrum seen by a particle injected at time $t'$~\cite{NghiemCosti2017,NghiemDangCosti2020} and contains only times after $t'$. The second is the spectrum that a weakly coupled auxiliary lead measures at the observation time $t$~\cite{Nordlander1999,CohenGullReichmanMillis2014,Krivenko2019} and contains only times before $t$.

After the loss is switched on, $A(\omega,t')$ in Fig.~\ref{fig:physics}(e) shows the loss-induced resonance within a time of the order of the inverse loss rate, because a particle injected after the switch evolves with the final loss rate alone. The height of this resonance nevertheless settles only a hundred inverse loss rates after the switch (Fig.~\ref{fig:physics}(g)). After the switch $A(\omega,t')$ depends on $t'$ only through the state at $t'$, so this longer time is the time that the state takes to adjust to the loss. $A_{\rm obs}(\omega,t)$ lags further behind in Fig.~\ref{fig:physics}(c) and (g), because it still contains times before the switch. After the loss is switched off, the resonance of the interacting impurity recovers to $2.8\pm0.2$ times its height with loss (Fig.~\ref{fig:physics}(d), (f) and (g)). A particle injected at the switch already sees half of this recovery, because it propagates without loss even though the state is still the stationary state with loss. For both switches and both spectra the height approaches its final value at late times at a rate set by the final half-width, the scaling known for the Kondo resonance in closed impurities~\cite{Nordlander1999}.

\textit{Conclusion.}---Truncating the cumulant hierarchy by order, as rank-truncated coupled cluster does, almost always fails to reach a physical, stable stationary state in near-continuum baths. The IC levels, which discard only hopping terms, never an on-site two-body term, converge systematically and always reach one. The closure rule applies directly to multi-orbital, multi-impurity and multi-bath models, and pruning lowers the cost, so the IC levels provide scalable solvers that treat interaction and dissipation on an equal footing and reach large, near-continuum baths. Here P-IC4 follows the resonance at the chemical potential across the pair-loss crossover and after a loss quench. With interaction, the loss first suppresses this resonance and then rebuilds it, and after the loss is switched off the resonance recovers.

\begin{acknowledgments}
We thank Zhen Huang for helpful discussions. This material is based upon work supported by the U.S. Department of Energy (DOE), Office of Science, Office of Basic Energy Sciences, Computational and Theoretical Chemistry program under Award No.~DE-SC0026045.
This work was further supported by a grant from the Alfred P. Sloan Foundation (FG-2024-22110).
This research used resources of the National Energy Research Scientific Computing Center (NERSC), a Department of Energy Office
of Science User Facility supported by the Office of Science of the U.S. Department of Energy under Contract
No.~DE-AC02-05CH11231, using NERSC award ERCAP0039863.
The authors used AI assistants (Claude, Anthropic) to write code, analysis scripts, and to draft and edit text. The authors reviewed and verified all code, results and text, and take full responsibility for the content of this Letter.
\end{acknowledgments}

\section*{End Matter}
\textit{Appendix: time-dependent spectra and widths.}---The second spectrum of Eq.~\eqref{eq:twospectra} is the spectral function obtained from the currents into a full and an empty auxiliary lead coupled weakly at frequency $\omega$~\cite{CohenGullReichmanMillis2014,CohenReichmanMillisGull2014,Antipov2017,Krivenko2019}. The first, of a particle injected at $t'$~\cite{NghiemCosti2017,NghiemDangCosti2020}, depends on the evolution before $t'$ only through the state at $t'$, so it shows how far the state has adjusted to the new loss rate, without the memory of earlier times that the second spectrum carries.
Both equal $A(\omega)$ in a stationary state. Out of equilibrium neither spectrum is guaranteed to be positive, and small negative values occur shortly after the switch. The integrals are cut off at $\tau\Gamma$ equal to sixty for the first and forty for the second, without a window function. Already a few $1/\Gamma$ after the switch, $A_{\rm obs}(\omega,t)$ is close to the spectrum obtained by joining the stationary $G^R$ after the switch for $\tau<t$ to the one before the switch for $\tau>t$, so its slow change reflects the times before the switch that its window still contains.

The half-width in Fig.~\ref{fig:physics}(b) comes from one of two fits. (i) Where the spectrum has a maximum within fifteen percent of $\Gamma$ of the chemical potential (filled markers), a Lorentzian with a linear background is fitted to this maximum. (ii) Where it has only a shoulder there or a maximum away from it (open markers), two Lorentzians are fitted to the low-energy spectrum, a broad one for the impurity level and one closer to the chemical potential for the resonance, and the half-width is that of the second. At small $U$ and weak loss, where $A(0)$ is not the height of a peak, the resonance emerges continuously as the loss grows, first as a shoulder and then as a separate peak that moves to $\omega=0$ and narrows.


\begin{thebibliography}{99}
\bibitem{Stefanini2025} M.~Stefanini, Y.-F. Qu, T.~Esslinger, S.~Gopalakrishnan, E.~Demler, and J.~Marino, Dissipative realization of Kondo models, Commun.\ Phys.\ \textbf{8}, 212 (2025). %

\bibitem{Qu2025} Y.-F. Qu, M.~Stefanini, T.~Shi, T.~Esslinger, S.~Gopalakrishnan, J.~Marino, and E.~Demler, Variational approach to the dynamics of dissipative quantum impurity models, Phys.\ Rev.\ B \textbf{111}, 155113 (2025). %

\bibitem{sonner_semigroup_2025} M.~Sonner, V.~Link, and D.~A. Abanin, Semigroup influence matrices for nonequilibrium quantum impurity models, Phys.\ Rev.\ Lett.\ \textbf{135}, 170402 (2025). %

\bibitem{Vanhoecke2026} M.~Vanhoecke, N.~Tsuji, and M.~Schir\`o, Dissipative Kondo physics in the Anderson impurity model with two-body losses, Phys.\ Rev.\ B \textbf{114}, 115110 (2026). %

\bibitem{Sponselee2018} K.~Sponselee, L.~Freystatzky, B.~Abeln, M.~Diem, B.~Hundt, A.~Kochanke, T.~Ponath, B.~Santra, L.~Mathey, K.~Sengstock, and C.~Becker, Dynamics of ultracold quantum gases in the dissipative Fermi--Hubbard model, Quantum Sci.\ Technol.\ \textbf{4}, 014002 (2019).

\bibitem{Honda2023} K.~Honda, S.~Taie, Y.~Takasu, N.~Nishizawa, M.~Nakagawa, and Y.~Takahashi, Observation of the sign reversal of the magnetic correlation in a driven-dissipative Fermi gas in double wells, Phys.\ Rev.\ Lett.\ \textbf{130}, 063001 (2023). %

\bibitem{Corman2019} L.~Corman, P.~Fabritius, S.~H\"ausler, J.~Mohan, L.~H. Dogra, D.~Husmann, M.~Lebrat, and T.~Esslinger, Quantized conductance through a dissipative atomic point contact, Phys.\ Rev.\ A \textbf{100}, 053605 (2019). %

\bibitem{Garraway1997} B.~M. Garraway, Nonperturbative decay of an atomic system in a cavity, Phys.\ Rev.\ A \textbf{55}, 2290 (1997). %

\bibitem{tamascelli_nonperturbative_2018} D.~Tamascelli, A.~Smirne, S.~F. Huelga, and M.~B. Plenio, Nonperturbative treatment of non-Markovian dynamics of open quantum systems, Phys.\ Rev.\ Lett.\ \textbf{120}, 030402 (2018). %

\bibitem{Park2024} G.~Park, Z.~Huang, Y.~Zhu, C.~Yang, G.~K.-L. Chan, and L.~Lin, Quasi-Lindblad pseudomode theory for open quantum systems, Phys.\ Rev.\ B \textbf{110}, 195148 (2024). %

\bibitem{huang_coupled_2026} Z.~Huang, G.~Park, G.~K.-L. Chan, and L.~Lin, Coupled Lindblad pseudomode theory for simulating open quantum systems, Phys.\ Rev.\ Lett.\ \textbf{136}, 090403 (2026). %

\bibitem{Thoenniss2025} J.~Thoenniss, I.~Vilkoviskiy, and D.~A. Abanin, Efficient pseudomode representation and complexity of quantum impurity models, Phys.\ Rev.\ B \textbf{112}, 155114 (2025). %

\bibitem{Arrigoni2013} E.~Arrigoni, M.~Knap, and W.~von der Linden, Nonequilibrium dynamical mean-field theory: An auxiliary quantum master equation approach, Phys.\ Rev.\ Lett.\ \textbf{110}, 086403 (2013). %

\bibitem{Dorda2014} A.~Dorda, M.~Nuss, W.~von der Linden, and E.~Arrigoni, Auxiliary master equation approach to nonequilibrium correlated impurities, Phys.\ Rev.\ B \textbf{89}, 165105 (2014). %

\bibitem{Dorda2015} A.~Dorda, M.~Ganahl, H.~G. Evertz, W.~von der Linden, and E.~Arrigoni, Auxiliary master equation approach within matrix product states: Spectral properties of the nonequilibrium Anderson impurity model, Phys.\ Rev.\ B \textbf{92}, 125145 (2015).

\bibitem{MartinSchwinger1959} P.~C. Martin and J.~Schwinger, Theory of many-particle systems. I, Phys.\ Rev.\ \textbf{115}, 1342 (1959).%

\bibitem{Bonitz2016} M.~Bonitz, \textit{Quantum Kinetic Theory}, 2nd ed. (Springer, Cham, 2016).%

\bibitem{DzhioevKosov2015} A.~A. Dzhioev and D.~S. Kosov, Superoperator coupled cluster method for nonequilibrium density matrix, J.\ Phys.\ A: Math.\ Theor.\ \textbf{48}, 015004 (2015). %

\bibitem{ShushkovMiller2019} P.~Shushkov and T.~F. Miller, Real-time density-matrix coupled-cluster approach for closed and open systems at finite temperature, J.\ Chem.\ Phys.\ \textbf{151}, 134107 (2019). %

\bibitem{C3L} H.-E. Li, Z.~Huang, and L.~Lin, Efficient simulations of spectra and transport for multiorbital quantum impurities, arXiv:2611.05185 (2026). %

\bibitem{Plankensteiner2022} D.~Plankensteiner, C.~Hotter, and H.~Ritsch, QuantumCumulants.jl: A Julia framework for generalized mean-field equations in open quantum systems, Quantum \textbf{6}, 617 (2022). %

\bibitem{Kerber2025} J.~Kerber, H.~Ritsch, and L.~Ostermann, The cumulant expansion approach: The good, the bad and the ugly, arXiv:2511.20115 (2025).

\bibitem{Joost2022DSL} J.-P. Joost, N.~Schl\"unzen, H.~Ohldag, M.~Bonitz, F.~Lackner, and I.~B\v{r}ezinov\'a, Dynamically screened ladder approximation: Simultaneous treatment of strong electronic correlations and dynamical screening out of equilibrium, Phys.\ Rev.\ B \textbf{105}, 165155 (2022). %

\bibitem{Akbari2012} A.~Akbari, M.~J. Hashemi, A.~Rubio, R.~M. Nieminen, and R.~van Leeuwen, Challenges in truncating the hierarchy of time-dependent reduced density matrices equations, Phys.\ Rev.\ B \textbf{85}, 235121 (2012).%

\bibitem{Piecuch2010} P.~Piecuch, Active-space coupled-cluster methods, Mol.\ Phys.\ \textbf{108}, 2987 (2010).

\bibitem{ShenPiecuch2012} J.~Shen and P.~Piecuch, Combining active-space coupled-cluster methods with moment energy corrections via the CC($P$;$Q$) methodology, with benchmark calculations for biradical transition states, J.\ Chem.\ Phys.\ \textbf{136}, 144104 (2012).

\bibitem{GururanganPiecuch2023} K.~Gururangan and P.~Piecuch, Converging high-level coupled-cluster energetics via adaptive selection of excitation manifolds driven by moment expansions, J.\ Chem.\ Phys.\ \textbf{159}, 084108 (2023).

\bibitem{EcksteinWerner2010} M.~Eckstein and P.~Werner, Nonequilibrium dynamical mean-field calculations based on the noncrossing approximation and its generalizations, Phys.\ Rev.\ B \textbf{82}, 115115 (2010). %

\bibitem{Lacroix1981} C.~Lacroix, Density of states for the Anderson model, J.\ Phys.\ F: Met.\ Phys.\ \textbf{11}, 2389 (1981).%

\bibitem{Kashcheyevs2006} V.~Kashcheyevs, A.~Aharony, and O.~Entin-Wohlman, Applicability of the equations-of-motion technique for quantum dots, Phys.\ Rev.\ B \textbf{73}, 125338 (2006).%

\bibitem{PedersenWacker2005} J.~N. Pedersen and A.~Wacker, Tunneling through nanosystems: Combining broadening with many-particle states, Phys.\ Rev.\ B \textbf{72}, 195330 (2005).%

\bibitem{Jin2008} J.~Jin, X.~Zheng, and Y.~Yan, Exact dynamics of dissipative electronic systems and quantum transport: Hierarchical equations of motion approach, J.\ Chem.\ Phys.\ \textbf{128}, 234703 (2008).%

\bibitem{LiHEOM2012} Z.~Li, N.~Tong, X.~Zheng, D.~Hou, J.~Wei, J.~Hu, and Y.~Yan, Hierarchical Liouville-space approach for accurate and universal characterization of quantum impurity systems, Phys.\ Rev.\ Lett.\ \textbf{109}, 266403 (2012). %

\bibitem{Dan2023} X.~Dan, M.~Xu, J.~T. Stockburger, J.~Ankerhold, and Q.~Shi, Efficient low-temperature simulations for fermionic reservoirs with the hierarchical equations of motion method: Application to the Anderson impurity model, Phys.\ Rev.\ B \textbf{107}, 195429 (2023).%

\bibitem{Xu2026} M.~Xu, V.~Vadimov, J.~T. Stockburger, and J.~Ankerhold, Colloquium: Simulating non-Markovian dynamics in open quantum systems, Rev.\ Mod.\ Phys.\ \textbf{98}, 021002 (2026).%

\bibitem{companion} T.~Blommel and V.~Vl\v{c}ek, Transport across the loss-driven crossover of an interacting quantum dot: interaction-complete cumulant hierarchies for open quantum impurities, in preparation.

\bibitem{Debertolis2021} M.~Debertolis, S.~Florens, and I.~Snyman, Few-body nature of Kondo correlated ground states, Phys.\ Rev.\ B \textbf{103}, 235166 (2021).%

\bibitem{Riegger2018} L.~Riegger, N.~Darkwah Oppong, M.~H\"ofer, D.~R. Fernandes, I.~Bloch, and S.~F\"olling, Localized magnetic moments with tunable spin exchange in a gas of ultracold fermions, Phys.\ Rev.\ Lett.\ \textbf{120}, 143601 (2018).%

\bibitem{DSL} T.~Blommel and V.~Vl\v{c}ek, Ladder resummations and time-linear Green's functions for two-body loss and gain in open quantum systems, arXiv:2612.06643 (2026).

\bibitem{Lax1963} M.~Lax, Formal theory of quantum fluctuations from a driven state, Phys.\ Rev.\ \textbf{129}, 2342 (1963).%

\bibitem{Hewson1993} A.~C. Hewson, \textit{The Kondo Problem to Heavy Fermions} (Cambridge University Press, Cambridge, 1993).%

\bibitem{CohenGullReichmanMillis2014} G.~Cohen, E.~Gull, D.~R. Reichman, and A.~J. Millis, Green's functions from real-time bold-line Monte Carlo calculations: Spectral properties of the nonequilibrium Anderson impurity model, Phys.\ Rev.\ Lett.\ \textbf{112}, 146802 (2014).%

\bibitem{Antipov2017} A.~E. Antipov, Q.~Dong, J.~Kleinhenz, G.~Cohen, and E.~Gull, Currents and Green's functions of impurities out of equilibrium: Results from inchworm quantum Monte Carlo, Phys.\ Rev.\ B \textbf{95}, 085144 (2017).%

\bibitem{Krivenko2019} I.~Krivenko, J.~Kleinhenz, G.~Cohen, and E.~Gull, Dynamics of Kondo voltage splitting after a quantum quench, Phys.\ Rev.\ B \textbf{100}, 201104 (2019).%

\bibitem{NghiemCosti2017} H.~T.~M. Nghiem and T.~A. Costi, Time evolution of the Kondo resonance in response to a quench, Phys.\ Rev.\ Lett.\ \textbf{119}, 156601 (2017).%

\bibitem{Nordlander1999} P.~Nordlander, M.~Pustilnik, Y.~Meir, N.~S. Wingreen, and D.~C. Langreth, How long does it take for the Kondo effect to develop?, Phys.\ Rev.\ Lett.\ \textbf{83}, 808 (1999).%

\bibitem{NghiemDangCosti2020} H.~T.~M. Nghiem, H.~T. Dang, and T.~A. Costi, Time-dependent spectral functions of the Anderson impurity model in response to a quench with application to time-resolved photoemission spectroscopy, Phys.\ Rev.\ B \textbf{101}, 115117 (2020).%

\bibitem{CohenReichmanMillisGull2014} G.~Cohen, D.~R. Reichman, A.~J. Millis, and E.~Gull, Green's functions from real-time bold-line Monte Carlo, Phys.\ Rev.\ B \textbf{89}, 115139 (2014).%

\end{thebibliography}
\end{document}